\documentclass[sigconf]{acmart}
\usepackage{subcaption}
\usepackage{multirow}
\usepackage{dblfloatfix}
\usepackage{placeins}

\AtBeginDocument{%
  \providecommand\BibTeX{{%
    \normalfont B\kern-0.5em{\scshape i\kern-0.25em b}\kern-0.8em\TeX}}}
    
\setcopyright{acmlicensed}
\copyrightyear{2018}
\acmYear{2018}
\acmDOI{XXXXXXX.XXXXXXX}

\acmConference[Conference acronym 'XX]{Make sure to enter the correct
  conference title from your rights confirmation emai}{June 03--05,
  2018}{Woodstock, NY}
\acmISBN{978-1-4503-XXXX-X/18/06}

\begin{document}

\title{SARAF: Review-guided Sequence Augmentation with Reasoning and AI Feedback}

\author{Zixuan Li}
\email{zixuan@comp.nus.edu.sg}
\affiliation{%
  \institution{National University of Singapore}
  \country{Singapore}
}

\author{Yunshan Ma}
\email{ysma@smu.edu.sg}
\affiliation{%
  \institution{Singapore Management University}
  \country{Singapore}
}

\author{Lizi Liao}
\email{lzliao@smu.edu.sg}
\affiliation{%
  \institution{Singapore Management University}
  \country{Singapore}
}

\author{Tat-Seng Chua}
\email{dcscts@nus.edu.sg}
\affiliation{%
  \institution{National University of Singapore}
  \country{Singapore}
}

\renewcommand{\shortauthors}{Li et al.}

\begin{abstract}

User behavior sequences, typically logged in chronological order, are fundamental to many e-commerce tasks such as sequential recommendation and purchase intention prediction. However, these sequences are often short, which poses challenges for sequence modeling methods that rely on longer input data to perform well. To address this, recent works have explored augmenting short sequences with pseudo interactions in reverse order. While these approaches show promise, they often overlook guidance from the final task signal, leaving the connection between augmented data and downstream performance ambiguous. In this paper, we propose SARAF: Sequence Augmentation with Reasoning and AI Feedback. SARAF is a novel and model-agnostic framework that leverages large language models (LLMs) to enhance short user sequences. It enriches the data by extracting user and item features from textual context and generates augmented sequences through reasoning. To ensure alignment with downstream tasks, SARAF introduces an AI-based labeler that ranks augmentation candidates for each raw sequence, creating a preference dataset. This dataset is then used to improve augmentation quality through Direct Preference Optimization (DPO). We validate SARAF on multiple public datasets through extensive experiments. Results demonstrate that SARAF effectively addresses the short sequence issue and significantly boosts the performance of state-of-the-art sequential recommendation models. It also consistently outperforms existing augmentation methods, highlighting its potential for data-centric improvements in sequence modeling. 
\end{abstract}




\maketitle

\section{Introduction} 

User behavior data chronicles activities in a sequential manner, serving as a crucial resource for various tasks by revealing user preferences. In e-commerce, this sequential behavior data is integral to numerous recommendation tasks, including sequential recommendations and intention prediction. Initially, the sequence of item IDs interacted with by the user constituted the primary input for training algorithms. With advancements in Natural Language Processing (NLP), an increasing number of models are now incorporating textual information, such as item titles and attributes. However, a significant challenge remains: most user behavior sequences are relatively short.

Using the Yelp dataset \footnote{https://www.yelp.com/dataset} as an example, over 50\% of the sequences have a length of fewer than 5 interactions. Such short sequences provide limited behavioral signals, making it difficult to accurately infer user preferences. Existing methods often overlook these cases due to the challenges in interpreting them. Prior studies~\cite{ASReP, diffrec} have evaluated state-of-the-art (SOTA) sequential recommendation models across different sequence lengths and consistently observed degraded performance in short-sequence settings. This limitation poses significant challenges in real-world applications. For example, when users have only interacted with a few items, existing models struggle to make reliable next-item predictions due to insufficient contextual information.

Recently, this challenging problem has attracted increasing attention from researchers. A mainstream solution is reverse augmentation. It refers to the process of generating plausible preceding interactions given an observed user behavior sequence. By extending short sequences with inferred historical interactions, it enriches contextual signals and improves the model’s ability to capture user preferences under sparse data settings. The work by \cite{ASReP} first introduces this idea by generating pseudo items in reverse using transformer. Building on this concept, BiCAT \cite{BiCAT} proposes a bidirectional augmentation strategy, while DiffuASR \cite{diffrec} employs diffusion models to generate augmented sequences. Additionally, RepPad \cite{RepPad} demonstrates that even simple repetition of existing interactions can provide improvements. However, although these methods leverage the observed sequence to generate augmented interactions, they lack an explicit mechanism to align the augmentation process with downstream task performance. As a result, the generated sequences may be plausible but not necessarily beneficial for recommendation. Furthermore, most existing approaches treat augmentation as a black-box generation process, making it difficult to interpret.

To enable informed and interpretable augmentation with awareness of the downstream task, the generation process should incorporate explicit reasoning and receive feedback on the effectiveness of the generated sequences, allowing it to further improve. Explicit reasoning helps to guide the generation toward coherent and plausible interactions, while also improving interpretability. At the same time, feedback on augmentation quality allows the model to be refined based on its impact on downstream recommendation performance.
Compared to human feedback collection, leveraging an AI labeler provides a more scalable and cost-effective alternative. By evaluating candidate augmentations and providing preference signals, the model can be further optimized to better align with the target task.
In addition, we aim to effectively utilize available textual information, particularly user reviews. Reviews often summarize users' general preferences across different items, providing valuable contextual signals that can guide the generation of more personalized and semantically consistent augmentations.

With the motivations outlined above, we propose SARAF (Sequence Augmentation with Reasoning and AI Feedback), a model-agnostic framework for generating task-aware augmented sequences. To effectively leverage sequential data in textual form, we employ a Large Language Model (LLM) as the backbone for sequence augmentation.
Our approach consists of three stages. This staged design progressively equips the model with generation capability, structured reasoning, and task alignment. First, we perform supervised fine-tuning (SFT) on a base LLM using long behavior sequences, enabling it to learn reverse augmentation by generating plausible preceding interactions given an observed sequence. 
Second, we introduce reasoning-aware instruction tuning, where the model is further trained to produce structured intermediate reasoning that guides the generation process. This improves both the coherence of generated sequences and the interpretability of the augmentation.
Third, we incorporate downstream task feedback by constructing preference pairs from multiple candidate augmentations. Specifically, we generate multiple augmented sequences for the same input and evaluate their quality using an AI labeler instantiated by a preliminary sequential recommendation model. Based on these evaluations, we optimize the augmentation model using Direct Preference Optimization (DPO), explicitly aligning its generation with downstream recommendation performance.
To further enhance personalization, we leverage textual reviews to extract key characteristics of users and items using an off-the-shelf LLM. These features are incorporated as contextual signals, enabling more semantically consistent and user-specific augmentations.

The main contributions of this paper are summarized as follows:
\begingroup
\setlength{\leftmargini}{2em}
\setlength{\listisep}{0pt}
\begin{enumerate}
    \item We propose SARAF, a model-agnostic framework that leverages Large Language Models (LLMs) to address the short sequence problem via reverse augmentation with rich textual context.

    \item We introduce a reasoning-aware instruction tuning strategy that enables the model to generate augmented sequences with structured intermediate reasoning, improving both coherence and interpretability.

    \item We design an AI feedback mechanism that incorporates downstream task signals by constructing preference pairs using a sequential recommendation model, and optimize the augmentation model via Direct Preference Optimization (DPO) to explicitly align generation with recommendation performance.

    \item Extensive experiments on real-world datasets demonstrate the effectiveness and generality of SARAF, showing consistent improvements under short-sequence settings and compatibility with various recommendation models.
\end{enumerate}
\endgroup
\section{Related Work}

\subsection{Short Sequential Recommendation} \label{SSR}

Sequential recommendation is a crucial aspect of e-commerce, aiming to predict the next item a user will interact with based on their interaction history. Early research utilized Markov models, which were naturally suited to this task \cite{mdp2002,rendle2010fpmc,m3pp}. However, these models struggled to capture long-term dependencies due to the inherent limitations of the Markov property. With the advent of deep learning, RNN-based methods demonstrated their ability to capture complex relationships within behavior sequences \cite{gru4rec}. Beyond RNNs, CNNs and GNNs have also been applied to sequential recommendation tasks \cite{caser,srgnn}. The introduction of the Transformer architecture further enhanced performance in this domain, becoming the backbone of numerous methods \cite{bert4rec,prod2bert,s3rec}. Additionally, contrastive learning has gained popularity as it facilitates unsupervised training \cite{cl4sr,UBM}. Recently, large language models (LLMs) have been increasingly employed in recommendation tasks, with more details discussed in section \ref{LLM4Rec}. Concurrently, some methods have drawn inspiration from diffusion models \cite{diffrec,dreamrec}.

Despite these advancements, most existing methods struggle with short sequences, which constitute a significant portion of real-world data. A few studies have specifically focused on addressing the challenges of short sequential recommendations. It is intuitive to consider using side information to enhance short behavior sequences. DualSI \cite{dualSI} introduces a framework for learning to ask users appropriate questions to supplement behavior data. \cite{song2021nip} proposes the INSERT architecture, which leverages long sequential data from similar users, while \cite{wang2022effectively} presents a solution that models short and long sequences differently. Given that short sequences can be viewed as a cold start problem, some researchers have applied few-shot learning methods, such as meta-learning, to address it \cite{xie2019meta,meta2021wang,metaCSR}. For instance, MetaTL \cite{meta2021wang} randomly generates short sequences from long ones and performs meta-training on this data, enabling the model to handle short sequences effectively. However, this approach requires presetting the sequence length, which lacks flexibility. \cite{ASReP} suggests generating pseudo prior items to augment short sequences. \cite{BiCAT} further extends this idea by incorporating forward learning constraints to better preserve temporal consistency. Recently, DiffuASR \cite{diffrec} proposed a diffusion-based framework for pseudo item generation, and RepPad \cite{RepPad} introduced a simple yet effective repetition-based strategy. However, these methods primarily focus on generating plausible augmentations based on the observed sequence, without explicitly aligning the augmentation process with downstream task performance. As a result, the generated sequences may not always lead to improved recommendation quality, and the augmentation process often remains difficult to interpret.

\subsection{Large Language Model for Recommendation} \label{LLM4Rec}

Advancements in Natural Language Processing (NLP) have significantly influenced research in recommendation systems \cite{ITEM2VEC, prod2bert}. The introduction of the BERT \cite{bert} paved the way for BERT4Rec \cite{bert4rec}, which demonstrated the potential of using the BERT architecture for recommendation tasks. BERT4Rec treats sequences of item IDs as 'sentences' and utilizes bi-directional learning of user behavior via a cloze task to predict the next item. However, it does not leverage the rich textual information available and faces scalability issues with new items. Building on the T5 model \cite{T5}, P5 \cite{P5} reformulates various recommendation tasks into prompt inputs, using a unified encoder-decoder Transformer model to generate targets. Despite utilizing rich textual data of items, it generates targets as item IDs, making it less flexible in handling unseen items. \cite{UBM} promote a general user behavior model that uses the rich textual information of item sequences to contrastively pre-train a hierarchical Transformer-based model, which can then serve as a user behavior encoder for various downstream tasks.

The success of ChatGPT \footnote{https://openai.com/blog/chatgpt/} has captured widespread public interest, propelling AI research into a new era \cite{zhao2023survey,wu2023survey,singhal2023expertlevel,wu2023bloomberggpt}. With billions of parameters and exceptional capabilities in processing textual information, many early works have explored using LLMs directly for zero-shot recommendation with well-designed prompts \cite{wang2023zeroshot,hou2023large,gao2023chatrec}. However, such methods are often constrained by context length limitations and typically underperform compared to traditionally trained models \cite{gru4rec,sasrec}. Consequently, many studies focus on fine-tuning LLMs for recommendation tasks to achieve better results \cite{instructrec,ji2023genrec,tallrec}. These approaches typically formulate user behavior data as natural language inputs and train LLMs to generate recommendation outputs. InstructRec \cite{instructrec} and TALLRec \cite{tallrec} emphasize the importance of instruction tuning to generalize LLMs' zero-shot capabilities to unseen recommendation tasks. Another line of research leverages LLMs to generate intermediate content to assist recommendation tasks. GPT4Rec \cite{GPT4Rec} suggests generating search queries that represent a user's interests based on their interacted items, using these queries for product retrieval. \cite{LLMAug} use LLMs to generate aspects from item reviews for improved recommendation performance, while LLMRec \cite{wei2023llmrec} augments the edges and nodes of the user-item interaction graph via LLMs.

However, most LLM-based recommendation methods are constrained by the maximum context length and do not perform well on short sequences.

\subsection{Reasoning in Large Language Model}
Recent advances in large language models (LLMs) have enabled impressive reasoning capabilities across a range of tasks, including mathematical problem solving, commonsense inference, and multi-step question answering. Techniques such as Chain-of-Thought prompting~\cite{COT-2022}, Tree-of-Thoughts~\cite{TOT-2023}, and ReAct~\cite{yao2023react} have demonstrated that explicitly encouraging intermediate reasoning steps can lead to more reliable and interpretable outputs. Furthermore, recent works like Self-Refine~\cite{madaan2023selfrefine} and Reflexion~\cite{reflexion-2023} propose iterative refinement strategies, where the model critiques and revises its own outputs, showing strong performance gains in complex reasoning scenarios.
While most reasoning research has focused on domains such as QA, code generation, and planning, recent efforts~\cite{DRDT-2023, ReasoningRec-2024} have begun exploring its potential in recommendation systems. It suggests that reasoning-aware LLMs can not only enhance recommendation performance but also enable more interpretable decision processes.

\subsection{AI Feedback}
Reinforcement Learning with Human Feedback (RLHF) is proven to be the key recipe for aligning LLM with human preferences. Given its high cost in preference data collection, \cite{rlaif} verifies that replacing the human feedback with AI feedback can achieve on-par performance with much lower cost. Besides, instead of doing reinforcement learning which involve complicated computation, various alternatives emerges. For example, Direct Preference Optimization (DPO) \cite{dpo} become popular given its effectiveness and simplicity. It claims that the LLM itself could be a reward model. These great works inspire our design of an AI labeler, which is one of the key parts of our SARAF framework.
\section{Method}

\begin{figure*}[t]
	\centering
	\vspace{+0.3cm}
	\includegraphics[width=0.9\linewidth]{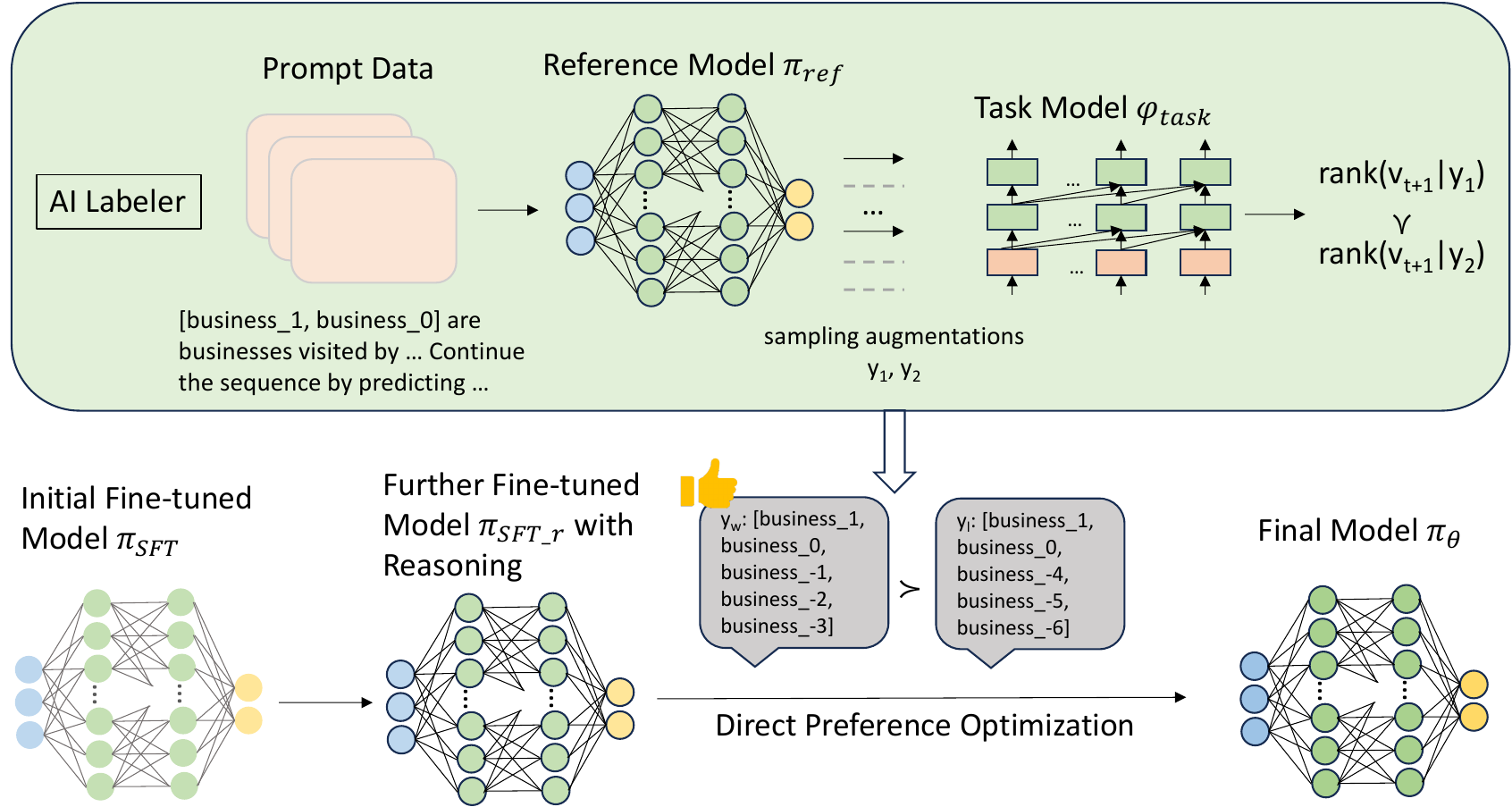}
	\caption{The overall design of SARAF. After getting the LLM fine-tuned with reasoning on long sequences for interpretable reverse augmentation, it is then used for sampling two augmentations given a prompt. These two augmentations are passed to the task model (i.e. sequential recommendation model). The one that leads to a higher ranking of the target wins over the other one. These preference data are then used to get the final model via DPO.}
	\vspace{-0cm}
	\label{framework}
\end{figure*}

Generating useful augmented sequences is challenging due to the lack of explicit supervision, the need to ensure coherent generation, and the requirement to align with downstream task objectives. To address these challenges, we adopt a staged design that progressively equips the model with generation capability, structured reasoning, and task-aware optimization.

The SARAF framework consists of three stages. In the first stage, we perform supervised fine-tuning (SFT) on long behavior sequences to equip a base LLM with the ability to conduct reverse augmentation. These long sequences provide ground truth for preceding interactions, enabling the model to learn general patterns of user behavior transitions across sequences, while conditioning on an observed sequence to generate plausible preceding interactions. In the second stage, we introduce reasoning-aware instruction tuning, where the model is further trained to produce structured intermediate reasoning that guides the augmentation process. This encourages the model to generate more coherent and interpretable augmentation sequences. These two stages correspond to $\pi_{SFT}$ and $\pi_{SFT_r}$ in Figure~\ref{framework} respectively. In the third stage, we incorporate downstream task feedback through an AI labeler, as illustrated in the upper half of Figure~\ref{framework}. Specifically, multiple candidate augmentations are sampled for the same input and evaluated by a preliminary sequential recommendation model to construct preference pairs. These preference signals are then used to optimize the augmentation model $\pi_{\theta}$ via Direct Preference Optimization (DPO), explicitly aligning the generation process with downstream recommendation performance.

We describe each stage in detail in the following subsections.

\subsection{Stage 1: Supervised Fine-tuning for Reverse Augmentation}

This stage aims to equip the model with the fundamental ability to perform reverse augmentation. As there is no explicit supervision for generating preceding interactions, we leverage long behavior sequences to construct pseudo training signals for this task. We first formalize the reverse augmentation problem, then introduce aspect feature generation to provide additional context, and finally describe the supervised fine-tuning procedure.

\paragraph{Reverse Augmentation.}
Let $s = [v_1, v_2, \dots, v_t]$ denote an observed user behavior sequence, where each $v_i$ represents an interacted item. Reverse augmentation aims to generate a sequence of plausible preceding interactions $s^{-} = [v_{-k}, \dots, v_0]$ given $s$, resulting in an augmented sequence:
\begin{equation}
y = [v_{-k}, \dots, v_0, v_1, \dots, v_t].
\end{equation}

\subsubsection{Aspect Feature Generation} 
\begin{figure}[!htb]
	\centering
	\vspace{+0.3cm}
	\includegraphics[width=1\linewidth]{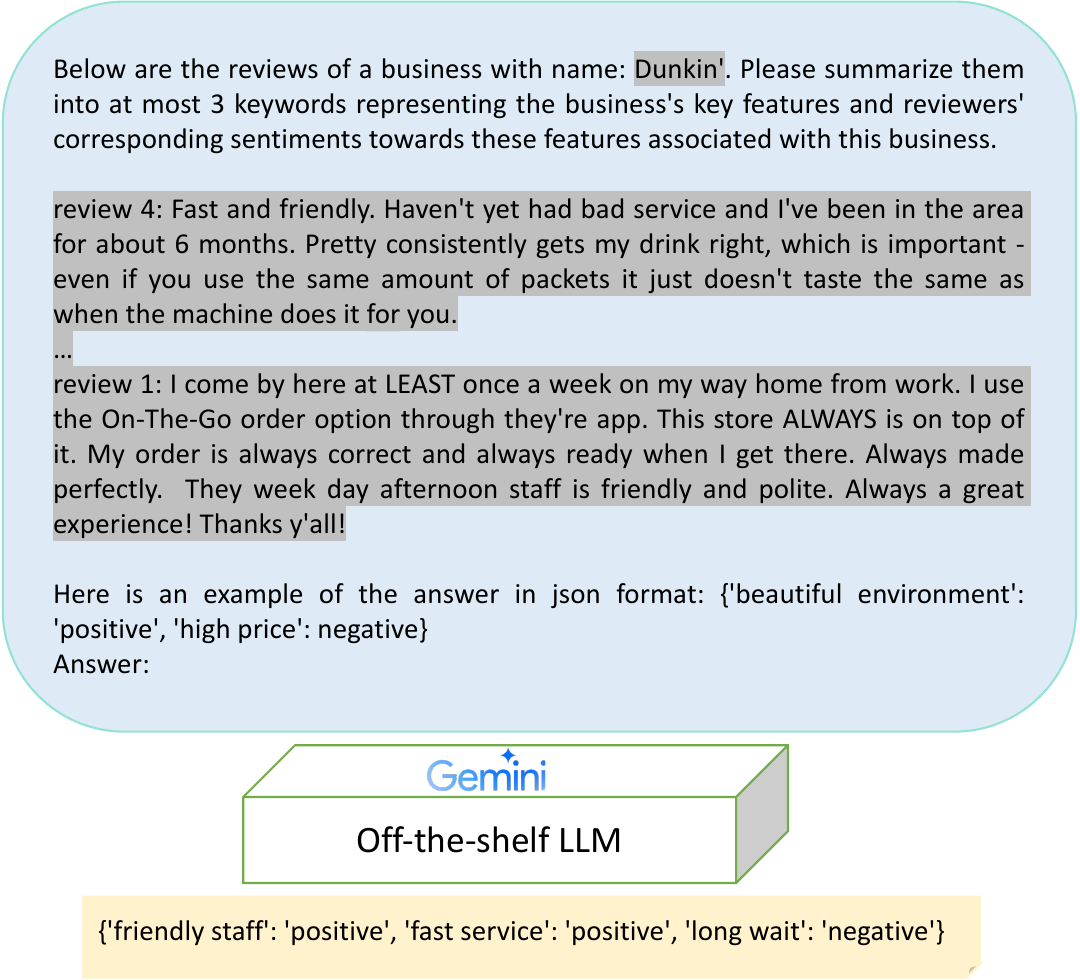}
	\caption{Aspect feature generation for business/item. The upper part contains the prompt input to the LLM, and the below part is the response generated as aspect feature. User aspect features are prepared in similar way.}
	\vspace{-0.2cm}
	\label{itemreview}
\end{figure}

To provide richer contextual information for sequence augmentation, we extract aspect-level features for both users and items from textual reviews using an off-the-shelf LLM\footnote{We used Gemini (https://gemini.google.com/).}. Here, “aspect” refers to interpretable user preferences or item characteristics expressed in natural language. Reviews often capture users' preferences and item characteristics in natural language, making them a valuable source of semantic signals.

For each user and item, we construct prompts based on their associated reviews and extract a small set of key aspect features along with corresponding sentiments or expectations, as illustrated in Figure~\ref{itemreview}. To ensure relevance and efficiency, we restrict the input to the most recent reviews (up to 100) and limit the number of extracted aspects to at most three. This design encourages the model to focus on the most informative signals while avoiding noise from excessive or outdated information. For items, the extracted aspects reflect salient properties (e.g., service quality or waiting time) along with associated sentiments. For users, the aspects capture preferences and expectations inferred from their interaction history. These complementary signals provide a more comprehensive representation for guiding sequence augmentation.

\begin{figure}[t]
	\centering
	\vspace{+0.3cm}
	\includegraphics[width=1\linewidth]{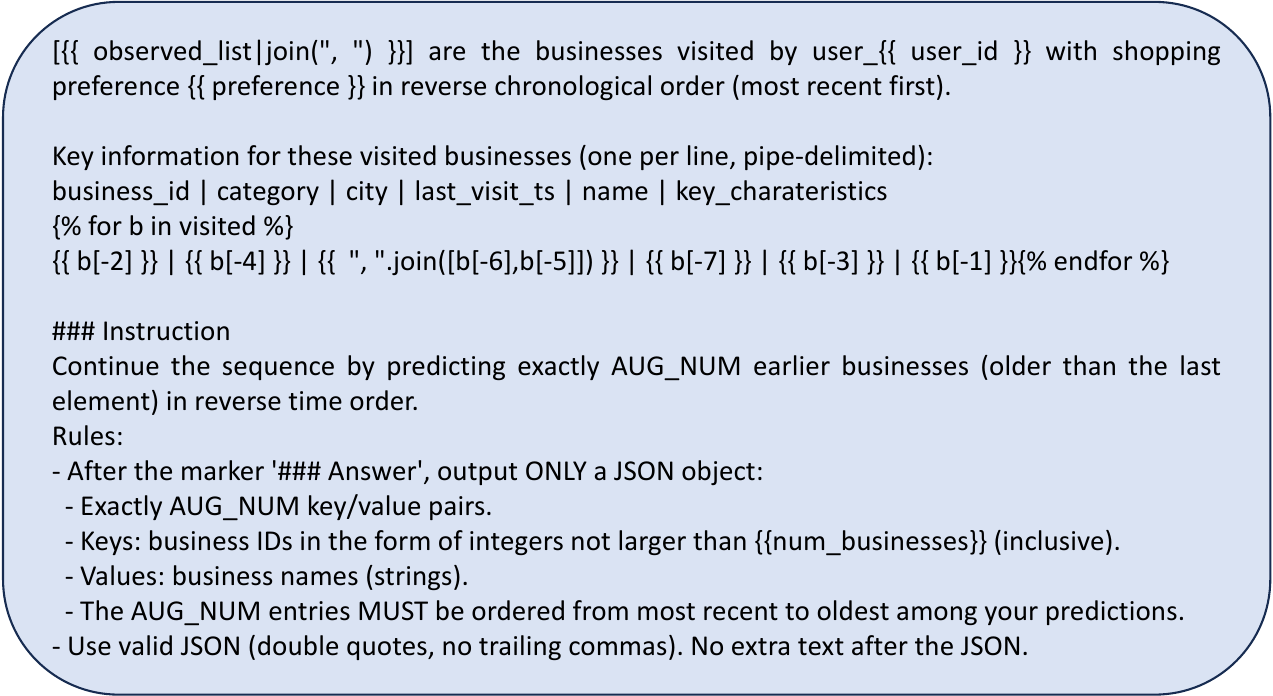}
    \caption{An example of the prompt template used for stage 1. The prompt encodes the observed sequence and contextual features, and instructs the model to generate preceding interactions in a structured JSON format.}
	\vspace{-0.2cm}
	\label{prompt_noreasoning}
\end{figure}

The extracted aspect features are represented as natural language text (formatted in a structured JSON form) rather than predefined categories, allowing the augmentation model to flexibly interpret semantically similar expressions and better leverage the language understanding capability of LLMs. Importantly, the extracted user aspect features serve a dual role. On one hand, they provide a high-level semantic summary of user preferences, enabling the model to better generalize across sequences by capturing shared behavioral patterns. On the other hand, they act as conditioning signals during augmentation, guiding the generation toward interactions that are consistent with the user’s preferences. This design allows the model to both leverage cross-sequence knowledge and maintain personalization within each generated sequence. These features are incorporated as contextual signals in the reverse augmentation process. Specifically, the extracted aspect features are incorporated into the input prompt of the LLM, where user aspects populate the “preference” field and item aspects populate the “key\_characteristics” field, as illustrated in Figure~\ref{prompt_noreasoning}.

\subsubsection{Supervised Fine-tuning}

In this stage, we fine-tune a pre-trained LLM, i.e. Llama-3.1-8B, to learn the reverse augmentation process. Since there is no explicit supervision for generating preceding interactions, we leverage long behavior sequences as pseudo training signals, where the true preceding interactions are available.

Given a sequence $s = [v_1, \dots, v_t]$, we construct training instances by selecting a suffix of the sequence (i.e., the most recent interactions) as the observed sequence $s^{obs}$, and using the corresponding preceding items $s^{-}$ as the target to be generated. The model is trained to generate the preceding interactions conditioned on the observed sequence and contextual features (e.g., aspect features), following an auto-regressive objective:
\begin{equation}
\mathcal{L}_{\text{SFT}} = - \mathbb{E}_{(s^{-}, s^{obs}) \sim \mathcal{D}} 
\left[ \log \pi_{SFT}(s^{-} \mid s^{obs}, c) \right]
\end{equation}
where $c$ denotes additional contextual information. The generated sequences are serialized in JSON format for structured output, while the underlying learning objective remains standard conditional sequence generation.

We adopt a parameter-efficient fine-tuning approach using LoRA~\cite{lora}, which enables efficient adaptation of the base model with a small number of trainable parameters. During training, the input consists of a structured prompt constructed from the observed sequence and contextual features (e.g., aspect features), while the target corresponds to the generated preceding interactions. An example of the prompt template is shown in Figure~\ref{prompt_noreasoning}. A special token is used to separate the prompt and target segments, and only the target tokens are used for loss computation, following standard masked auto-regressive training. This design ensures that the model focuses on learning the conditional generation of preceding interactions given the observed sequence and contextual information.

This stage equips the model with the basic capability to generate plausible preceding interactions. However, the generation remains unconstrained and is not yet explicitly aligned with downstream task objectives, which motivates the subsequent stages.

\subsection{Stage 2: Reasoning-Aware Instruction Tuning}

While the model obtained from Stage 1 ($\pi_{SFT}$) is capable of generating plausible preceding interactions, the generation process remains largely unconstrained and lacks interpretability. To address this limitation, we introduce reasoning-aware instruction tuning, where the model is further trained to generate intermediate reasoning alongside the augmented sequence. The goal is to guide the generation process by encouraging the model to explicitly model the underlying factors that influence user behavior, such as preference patterns and item characteristics, before producing the final augmentation.

\subsubsection{Reasoning-Enhanced Data Construction}

To enable this training, we construct reasoning-enhanced training data by augmenting each training instance with a corresponding reasoning trace. Given an observed sequence $s^{obs}$, contextual information $c$ (e.g., aspect features), and the ground truth prior items, we then employ an off-the-shelf LLM\footnote{gemma-3-27b-it} to produce a corresponding reasoning trace that explains how the preceding interactions are inferred based on the observed sequence and contextual signals. 
The reasoning trace captures key factors such as inferred user preferences, consistency with historical behavior patterns, and semantic relationships between items. It serves as a structured explanation of the augmentation process rather than a ground-truth decomposition. The prompt used for reasoning generation is provided in Appendix ~\ref{reasoning_preparation_prompt}.

\subsubsection{Instruction Tuning with Reasoning}
The model is then further trained to jointly generate the reasoning trace and the augmented sequence in a structured format. During training, the reasoning phase is supervised using the constructed reasoning traces, while the answer phase corresponds to the target augmented sequence. By jointly learning these two components, the model is encouraged to internalize a structured generation process in which reasoning serves as an intermediate step guiding the final output, rather than relying on unconstrained generation. Formally, the training objective is:
\begin{equation}
\mathcal{L}_{\text{SFT\_r}} = - \mathbb{E}_{(r, s^{-}, s^{obs}) \sim \mathcal{D}} 
\left[ \log \pi_{SFT\_r}(r, s^{-} \mid s^{obs}, c) \right]
\end{equation}
where $r$ denotes the reasoning trace.

This formulation encourages the model to internalize a structured generation process, where reasoning acts as an intermediate representation that guides the final output. The prompt template used for instruction tuning with reasoning is provided in Appendix ~\ref{prompt_wreasoning}. Specifically, the prompt follows a two-phase structure: a reasoning phase, where the model is instructed to analyze user behavior patterns (e.g., preferences, temporal dynamics, and item characteristics) in natural language, followed by an answer phase, where the model outputs the generated preceding interactions in a structured JSON format. This design encourages the model to first form a coherent rationale before producing the final augmentation.

We emphasize that the reasoning traces are not assumed to be uniquely correct or authoritative. Instead, they serve as a structured heuristic that provides useful inductive bias for the generation process. By learning to produce reasoning during training, the model internalizes this structured behavior, rather than relying on inference-time prompting strategies such as chain-of-thought. This design improves both the coherence and interpretability of the generated augmentations, and provides a stronger foundation for subsequent alignment with downstream task objectives in Stage 3.

\subsection{Stage 3: Preference Optimization with AI Feedback}
While the model obtained from the previous stages ($\pi_{SFT\_r}$) can generate coherent and interpretable augmentations, the generation process is not yet explicitly aligned with the downstream task objective. In particular, there is no direct supervision signal indicating whether a generated augmentation is beneficial for improving recommendation performance. To address this, we introduce a preference learning framework that incorporates downstream task feedback to guide the augmentation process. Since there is no ground-truth label for augmentation quality, we instead evaluate candidate augmentations based on their effectiveness in the downstream sequential recommendation task, and learn from relative preferences.

\subsubsection{Preference Data Construction via AI Labeler}
As illustrated in the upper half of Figure~\ref{framework}, for each prompt constructed from the observed sequence and contextual features, we sample two candidate augmented sequences $y_1$ and $y_2$ using the reference model $\pi_{ref}$. The reference model $\pi_{ref}$ is instantiated from the reasoning-aware model $\pi_{SFT\_r}$. Although they share the same initialization, they are conceptually distinct. $\pi_{SFT\_r}$ serves as the trainable policy that is further optimized using preference data to $\pi_\theta$, while $\pi_{ref}$ is kept fixed to provide a reference distribution in the DPO objective.

These candidates are then evaluated by a preliminarily trained sequential recommendation model $\phi_{task}$, which serves as an AI labeler. In our experiments, $\phi_{task}$ is instantiated with SASRec~\cite{sasrec}. It is trained on interaction sequences to capture general user behavior patterns, but does not have access to future interactions used in the final evaluation.
To avoid data leakage, the AI feedback process only uses the training portion of each sequence, while later interactions reserved for validation and test are never used in augmentation or preference construction. For example, given a sequence $s=[v_1,v_2,v_3,v_4,v_5]$, the training portion $[v_1,v_2,v_3]$ is used, where $[v_1,v_2]$ serves as the input and $v_3$ as the target item. The ranking performance of $v_3$ under different augmented sequences is then used to construct preference pairs. The later items $v_4$ and $v_5$ are reserved exclusively for downstream evaluation.

The quality of each augmented sequence is assessed based on the ranking of the ground-truth item. Specifically, given an augmented sequence $y$, we evaluate the rank of the target next item $v_{t+1}$ among all candidate items. The augmentation that results in a higher ranking of the ground-truth item is considered the preferred sample. Formally, a preference pair $(y_w, y_l)$ is constructed such that:
\begin{equation}
rank(v_{t+1} \mid y_w) \prec rank(v_{t+1} \mid y_l),
\end{equation}
where $y_w$ and $y_l$ denote the preferred (winning) and less preferred (losing) augmentations, respectively.

\subsubsection{Direct Preference Optimization}
Given the constructed preference dataset $\mathcal{D}_p$, we optimize the augmentation model using Direct Preference Optimization (DPO)~\cite{dpo}. DPO directly learns from pairwise preference data without requiring a separate reward model or iterative reinforcement learning procedures. This is particularly suitable in our setting, where preference signals are obtained offline from a downstream model. Compared to other preference optimization methods, DPO provides a simple and stable optimization framework, while leveraging a reference model to anchor the policy during training.

The DPO objective is defined as:
\begin{align}
\begin{split}
\mathcal{L}_{DPO}(\pi_\theta, \pi_{ref})  &= - \mathbb{E}_{(x,y_w,y_l)\sim\mathcal{D}_p}[\log \sigma(\beta \log {\frac{\pi_\theta(y_w|x)}{\pi_{ref}(y_w|x)}} \\
&\quad - \beta \log \frac{\pi_\theta(y_l|x)}{\pi_{ref}(y_l|x)})]
\end{split}
\end{align}
where $\beta$ controls the strength of preference optimization relative to the reference model.

This formulation allows the model to incorporate downstream task signals into the generation process by encouraging it to prefer augmentations that lead to better recommendation performance. As a result, the augmentation model is explicitly aligned with the end task, addressing the limitation of prior approaches that rely solely on plausibility-based generation. In this sense, the sequential recommendation model acts as an indirect supervisor that provides task-aware feedback for refining the augmentation process.

\paragraph{Grounding Generated Outputs to Item IDs.}
Since the augmentation model generates item descriptions in natural language (e.g., product titles), it is necessary to map these outputs back to discrete item IDs for downstream evaluation. To achieve this, we perform a fuzzy matching procedure between the generated text and the item catalog.
Specifically, each generated item is matched to the closest item in the candidate pool based on string similarity, and a similarity threshold is applied to filter low-confidence matches. The threshold is treated as a hyper-parameter to balance coverage and precision. This grounding step ensures that the generated augmentations can be consistently integrated into the sequential recommendation pipeline.

\section{Experiment}

In this section, we evaluate SARAF and compare it with various augmentation baselines. We evaluate the augmented sequences using SASRec as the backbone model across three real-world datasets. In addition to overall performance comparison, we conduct ablation studies to analyze the contribution of each component in SARAF, and provide further analysis to gain insights into its behavior.

\subsection{Experiment Setup}
\subsubsection{Dataset}

\begin{table}[!htbp]
\small
\caption{\label{table:saraf_stats} Statistics of the processed datasets.}
\vspace{-0.2cm}
\renewcommand*{\arraystretch}{1.1}

\centering
\begin{tabular}{lllll}
\toprule
\multicolumn{1}{l|}{}                    & \# of users & \# of items& average length& sparsity\\ \hline
\multicolumn{1}{l|}{Beauty}  & 22,363	& 12,101	& 8.9	& 99.92\% \\ 
\multicolumn{1}{l|}{Toys}     & 19,412 & 11,924	& 8.6 & 99.93\%	  \\ 
\multicolumn{1}{l|}{Yelp}     & 65,039 & 38,861	& 12.3 & 99.97\%	  \\ \hline
\end{tabular}

\vspace{0cm}
\end{table}

We conduct experiments on three real-world datasets: Amazon Beauty, Amazon Toys, and Yelp. These datasets are selected as they contain both sequential interaction data and rich textual reviews, which are essential for our framework.

\begin{itemize}
\item[--] \textbf{Amazon Beauty}\footnote{https://cseweb.ucsd.edu/~jmcauley/datasets.html\#amazon\_reviews} contains user interactions and reviews of products in the Beauty category. It is widely used in sequential recommendation research and is known for its high sparsity, making it suitable for evaluating performance under short-sequence settings.

\item[--] \textbf{Amazon Toys}\footnote{https://cseweb.ucsd.edu/~jmcauley/datasets.html\#amazon\_reviews} consists of user interactions and reviews in the Toys category. It provides a complementary domain to evaluate the generality of the proposed method across different product categories.

\item[--] \textbf{Yelp}\footnote{https://www.yelp.com/dataset} contains user reviews of local businesses, such as restaurants and services. It differs from Amazon datasets in both domain and interaction characteristics, with more diverse business types and richer review content. Following prior work~\cite{diffrec, RepPad}, we use data from January 1, 2019 onward due to its large scale.
\end{itemize}

The statistics of the datasets are shown in Table~\ref{table:saraf_stats}. Following standard preprocessing in prior works~\cite{ASReP, diffrec, RepPad, BiCAT}, we apply 5-core filtering, where users and items with fewer than five interactions are removed. For evaluation, we adopt the commonly used leave-one-out (LOO) protocol, where for each user sequence, the last interaction is used for testing, the second last for validation, and the remaining interactions for training. To prevent data leakage, only training data are used for both augmentation model training and the construction of the AI labeler, ensuring that no future information is used in the sequence augmentation process.

\subsubsection{Baselines}

We compare SARAF with representative sequence augmentation baselines using the same backbone model for a fair comparison.

\begin{itemize}
\item[--] \textbf{None}: The backbone model is trained on the original interaction sequences without augmentation, serving as the basic reference.
\item[--] \textbf{Random}: Random pseudo items are sampled from the whole item set and prepended to the sequence. This baseline tests whether simply increasing sequence length with random items can help. 
\item[--] \textbf{ASReP~\cite{ASReP}}: ASReP is a reverse augmentation method that first reversely pre-trains a Transformer to predict prior items, then generates pseudo-prior items and prepends them to original sequences for next item prediction training.
\item[--] \textbf{BARec~\cite{BiCAT}}: BARec extends reverse augmentation by introducing additional forward-direction constraints during training. These constraints encourage the generated pseudo-prior items to be consistent with the observed sequence, improving the quality of augmentation.
\item[--] \textbf{DiffuASR~\cite{diffrec}}: DiffuASR is a diffusion-based augmentation method that generates pseudo-prior items through an iterative denoising process. We used the classifier-free variant as it does not require preparing a classifier model, and the results reported in the paper are similar to those of the classifier-guided version.
\item[--] \textbf{RepPad~\cite{RepPad}}: RepPad is a simple augmentation method that extends short sequences by repeating existing interactions from the original sequence. It does not involve model training, but reuses observed ones to increase sequence length.
\end{itemize}

These baselines cover a spectrum from simple heuristic augmentation to advanced model-based methods, enabling a comprehensive comparison with SARAF.

\subsubsection{Sequential Recommendation Model}
SARAF is designed to be model-agnostic. To demonstrate its effectiveness, we evaluate it using \textbf{SASRec}~\cite{sasrec}, a widely recognized sequential recommendation method. It leverages unidirectional self-attention layers to capture transitional patterns in user behavior sequences. We use the official implementation and follow the hyper-parameter settings recommended by the authors.

\subsubsection{Evaluation Metrics}
We evaluate performance using Hit Rate (HR) and Normalized Discounted Cumulative Gain (NDCG) at cutoff $K$, where $K \in \{5, 10, 20\}$. These metrics are widely adopted in sequential recommendation studies~\cite{sasrec, bert4rec, diffrec}.
HR@$K$ measures whether the ground-truth next item appears in the top-$K$ recommended items. NDCG@$K$ further considers the rank position of the ground-truth item, assigning higher scores when it is ranked closer to the top of the recommendation list.

\begin{table*}[t]
\centering
\footnotesize
\setlength{\tabcolsep}{3pt}
\renewcommand{\arraystretch}{1.08}

\vspace{0.1cm}
\caption{Main results of different augmentation methods on the Beauty, Toys, and Yelp datasets with SASRec as the backbone model. N and H denote NDCG and Hit Rate, respectively.}
\label{table:saraf-main}

\begin{tabular}{l|cccccc||cccccc||cccccc}
\toprule

& \multicolumn{6}{c||}{Beauty}
& \multicolumn{6}{c||}{Toys}
& \multicolumn{6}{c}{Yelp} \\

\cline{2-19}

Augmentation
& N@5 & H@5 & N@10 & H@10 & N@20 & H@20
& N@5 & H@5 & N@10 & H@10 & N@20 & H@20
& N@5 & H@5 & N@10 & H@10 & N@20 & H@20 \\

\midrule

None
& .3092 & .4101 & .3422 & .5125 & .3724 & .6319
& .2944 & .3949 & .3281 & .4995 & .3590 & .6220
& .5936 & .7901 & .6298 & .9004 & .6418 & .9471 \\

Random
& .2633 & .3534 & .2945 & .4500 & .3239 & .5669
& .2391 & .3317 & .2723 & .4348 & .3035 & .5585
& .5633 & .7593 & .6031 & .8811 & .6180 & .9391 \\

ASReP
& .2844 & .3830 & .3193 & .4913 & .3491 & .6094
& .2802 & .3806 & .3141 & .4854 & .3463 & .6129
& .5772 & .7715 & .6151 & .8871 & .6292 & .9421 \\

DiffuASR
& .2249 & .3158 & .2555 & .4107 & .2846 & .5264
& .1994 & .2847 & .2326 & .3874 & .2638 & .5115
& .5260 & .7203 & .5730 & .8638 & .5916 & .9365 \\

RepPad
& .2610 & .3538 & .2938 & .4556 & .3244 & .5768
& .2492 & .3388 & .2822 & .4412 & .3143 & .5688
& .6024 & .7734 & .6342 & .8709 & .6492 & .9295 \\

BARec
& .3025 & .4024 & .3355 & .5047 & .3662 & .6263
& .2820 & .3841 & .3149 & .4861 & .3467 & .6120
& .5793 & .7736 & .6161 & .8856 & .6302 & .9407 \\

SARAF
& \textbf{.3212} & \textbf{.4266}
& \textbf{.3537} & \textbf{.5274}
& \textbf{.3833} & \textbf{.6447}

& \textbf{.3025} & \textbf{.4070}
& \textbf{.3375} & \textbf{.5155}
& \textbf{.3693} & \textbf{.6414}

& \textbf{.6155} & \textbf{.8055}
& \textbf{.6504} & \textbf{.9116}
& \textbf{.6622} & \textbf{.9574} \\

\bottomrule
\end{tabular}

\vspace{-0.2cm}

\end{table*}

\subsubsection{Implementation Details}
We use the Gemini Pro v1 API to extract up to three aspect features for each user and item/business, along with their associated sentiments or expectations. Reasoning traces are generated using the gemma-3-27b-it model.
All models are trained on a single 80GB A100/H100 GPU. We adopt BF16 precision and parameter-efficient fine-tuning with LoRA to improve memory efficiency. The maximum sequence length is set to 50, and models are trained for 2 epochs. The batch size and gradient accumulation steps are adjusted for each dataset and training stage to balance computational efficiency and memory usage. For example, in Stage 1, we use a batch size of 8 with 4 gradient accumulation steps.
Several hyper-parameters are tuned for each dataset, including the number of augmented items, the fuzzy matching threshold for item grounding, and the rank difference threshold for constructing preference pairs. During preference data construction, candidate augmentations are generated using sampling strategy to encourage diversity, while greedy decoding is used during final inference. The DPO temperature parameter $\beta$ is set to 0.1.
For the recommendation models used in evaluation, we follow the hyper-parameter settings from their original implementations. All experiments are repeated at least three times, and the average results are reported.

\subsection{Main Result}

As shown in Table~\ref{table:saraf-main}, SARAF consistently outperforms all baselines across all datasets, demonstrating the effectiveness of the proposed augmentation strategy.

Among the baselines, random augmentation leads to degraded performance, as randomly generated items introduce noise rather than useful contextual signals. ASReP shows suboptimal performance under our strict setting where only training data is used for augmentation, limiting its ability to generate high-quality pseudo-prior items. BARec improves upon ASReP by introducing forward-direction constraints, resulting in more stable augmentation. DiffuASR, despite its strong performance reported in prior work, does not perform as well in our setting. 
RepPad, as a simple heuristic method, achieves competitive results only on the Yelp dataset. This may be because Yelp interactions are often associated with local and routine behaviors, where repeating past interactions can provide useful signals.

\begin{figure}[!htb]
	\centering
	\includegraphics[width=1\linewidth]{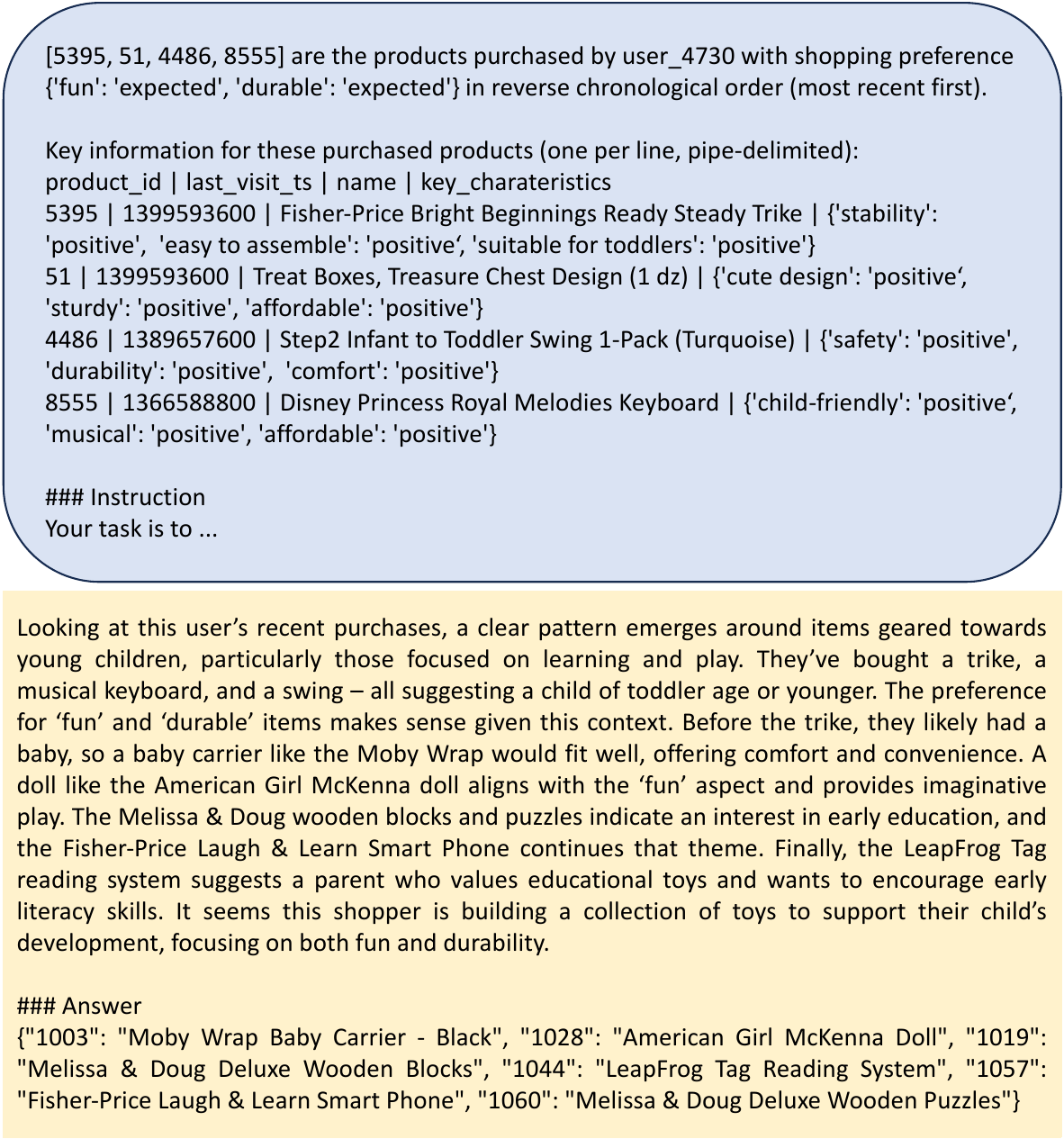}
	\vspace{-0.3cm}
	\caption{Illustration on the explainability of the SARAF augmentation results. The above half illustrates a prompt and the below half shows the reasoning and the augmentation generated.}
	\vspace{-0.2cm}
	\label{explainability}
\end{figure}

\begin{figure}[!htbp]
	\centering
	\includegraphics[width=0.9\linewidth]{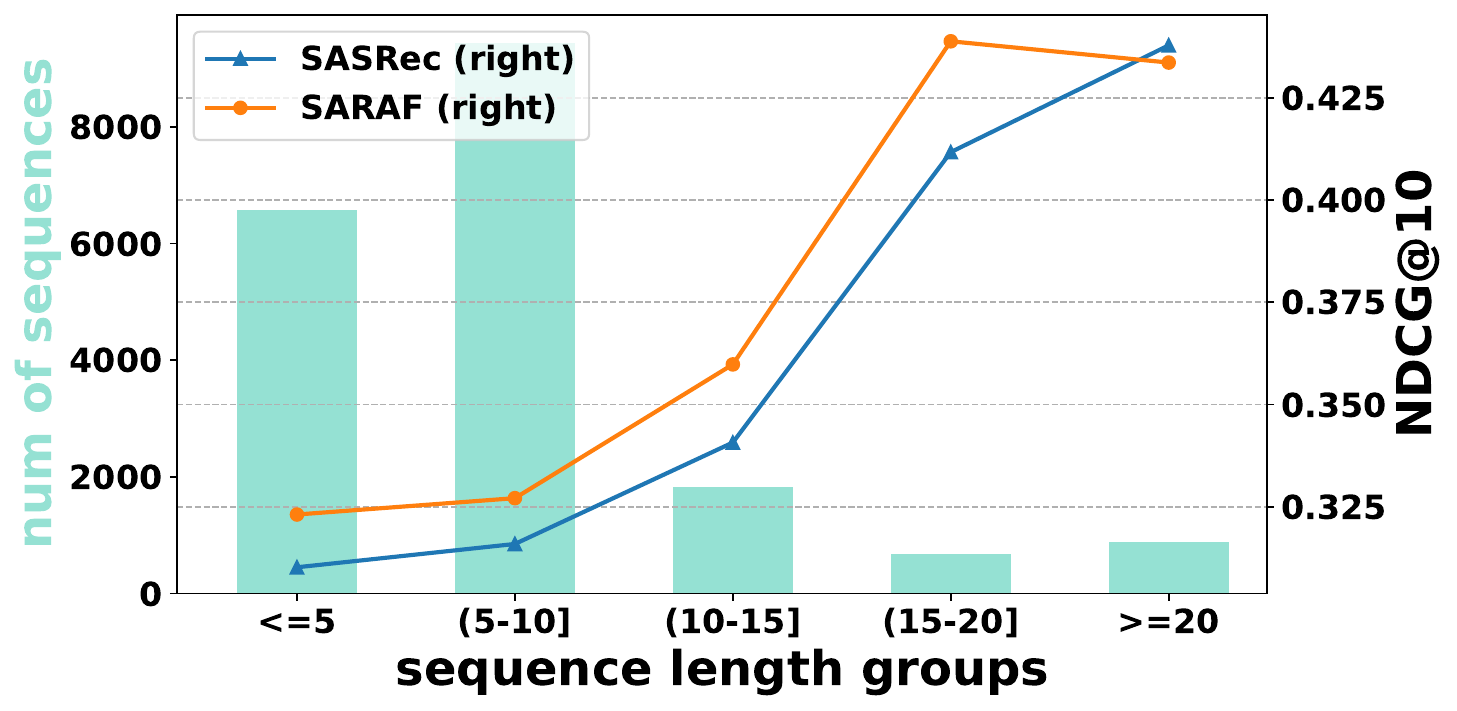}
	\caption{Illustration of the performance of SARAF on different sequence length groups versus the performance of original SASRec on the Toys dataset.} 
	\vspace{-0.2cm}
	\label{perf_imp}
\end{figure}

\begin{figure*}[!t]
	\centering

	\begin{subfigure}[b]{0.3\linewidth}
		\centering
		\includegraphics[width=\linewidth]{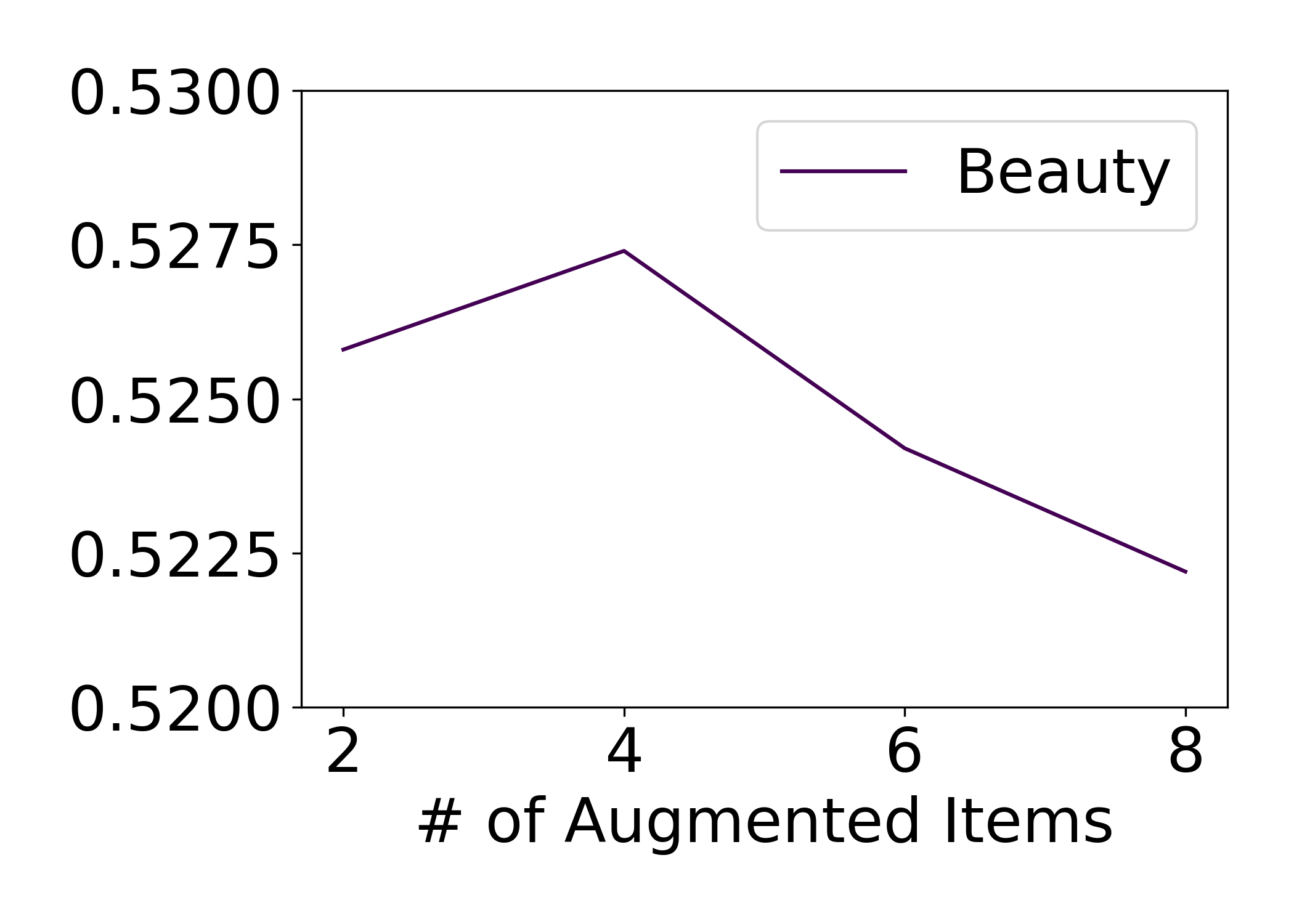}
		\caption{Beauty}
		\label{fig:augnum1}
	\end{subfigure}
	\begin{subfigure}[b]{0.3\linewidth}
		\centering
		\includegraphics[width=\linewidth]{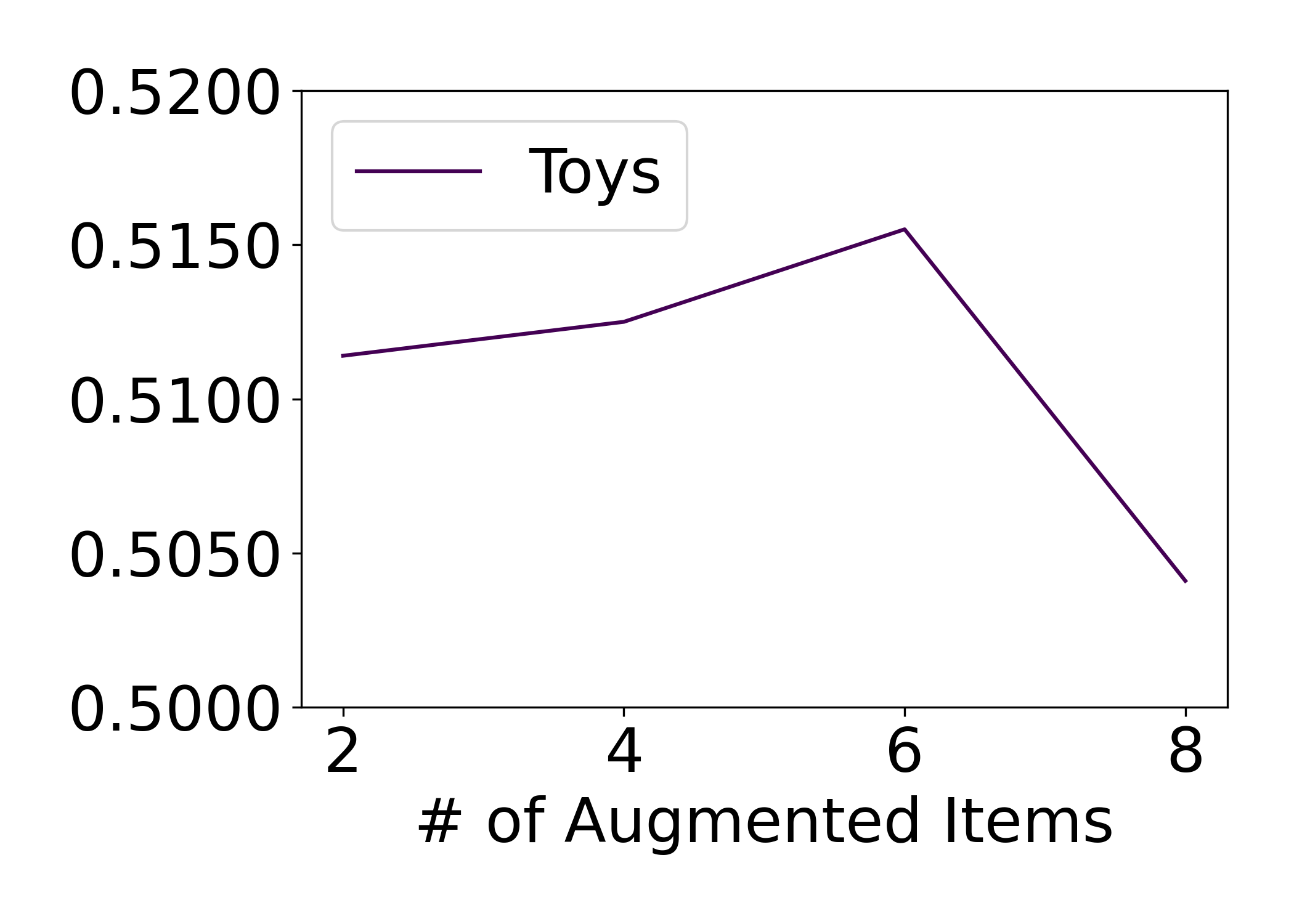}
		\caption{Toys}
		\label{fig:augnum2}
	\end{subfigure}
	\begin{subfigure}[b]{0.3\linewidth}
		\centering
		\includegraphics[width=\linewidth]{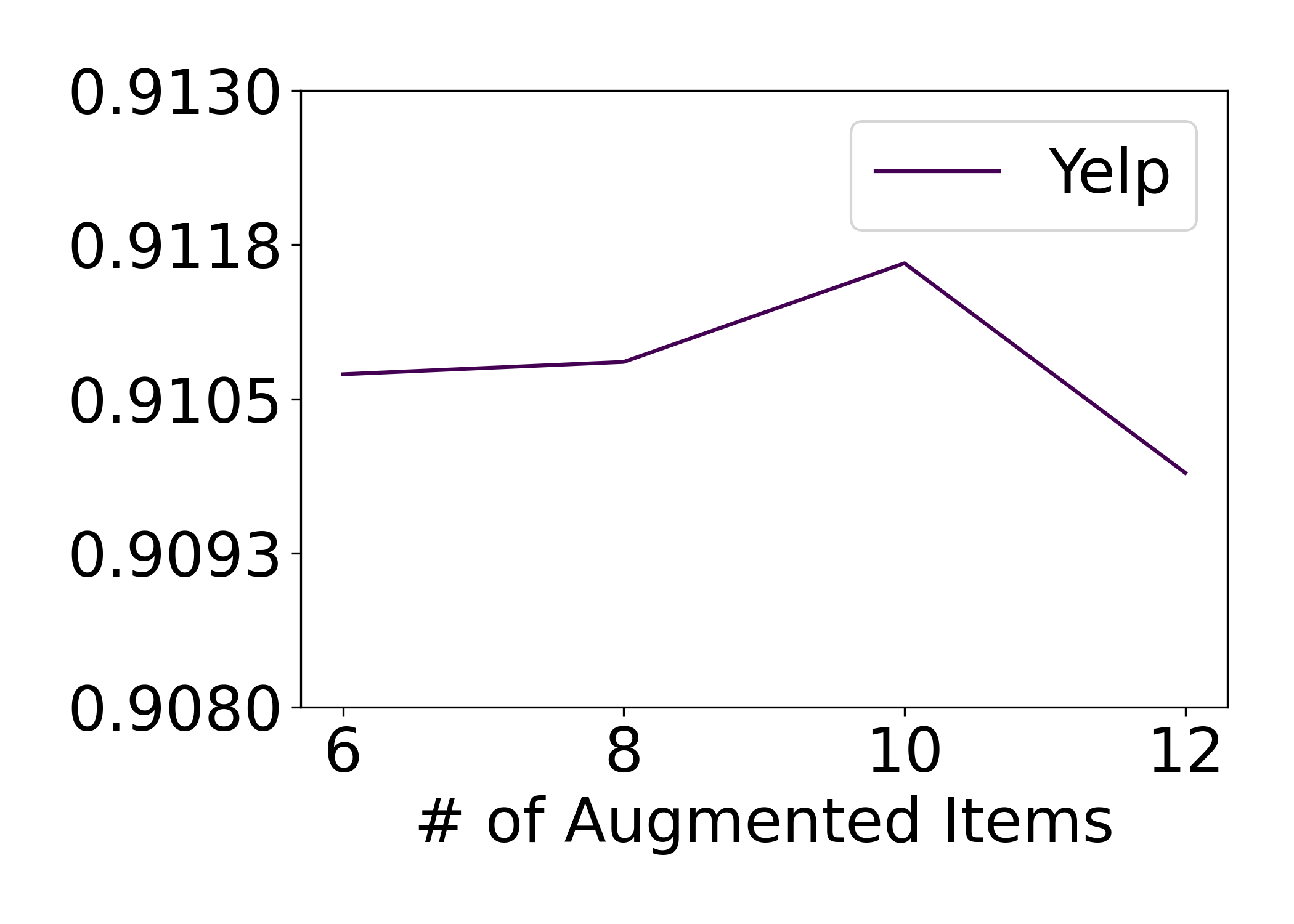}
		\caption{Yelp}
		\label{fig:augnum3}
	\end{subfigure}

	\caption{The HR@10 performance of SARAF with regard to different number of pseudo item augmentation.}
	\label{fig:augnum_ablation}
\end{figure*}

In contrast, SARAF achieves consistent improvements by explicitly incorporating reasoning and downstream task feedback, enabling the generation of more informative and task-aligned augmentations. In addition, SARAF provides interpretable augmentation results. An example is shown in Figure~\ref{explainability}, where the reasoning process explains how the augmented interactions are generated based on user preferences and observed behavior.

To further analyze the impact across different sequence lengths, Figure~\ref{perf_imp} presents performance grouped by sequence length. SARAF shows substantial improvements on short sequences, where data sparsity is most severe, while maintaining comparable performance on longer sequences. This behavior is expected, as the benefit of augmentation is more pronounced when user interaction signals are limited. As sequence length increases, the interaction history becomes more informative and sufficient for preference modeling, reducing the advantage of augmentation. Consequently, the relative performance improvement of SARAF diminishes for longer sequences.

\subsection{Ablation Study}
To gain a deeper understanding of why SARAF is effective and how each part plays its role in the overall framework, we conducted the following ablation studies.

\begin{figure}[!htb]
	\centering
	\includegraphics[width=0.9\linewidth]{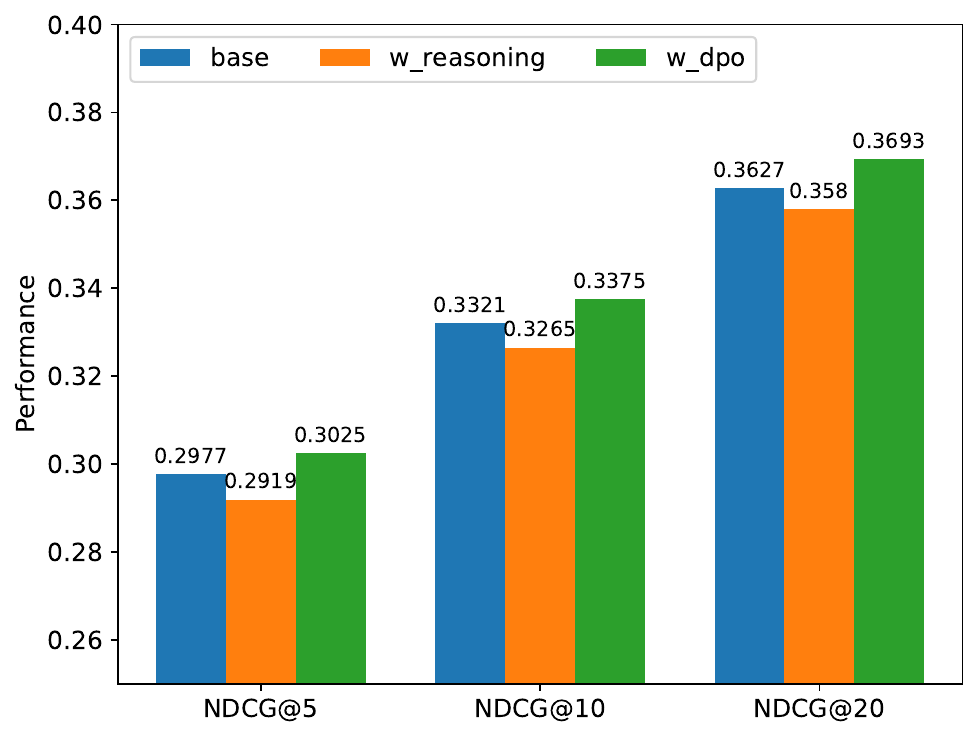}
	\caption{Comparison of SARAF performance in three settings for ablation study conducted on Toys dataset.}
	\label{ablation}
\end{figure}

\subsubsection{Effect of Reasoning and DPO}

As shown in Figure~\ref{ablation}, introducing reasoning-aware training in Stage 2 (w\_reasoning) leads to a slight drop in downstream performance. This may be attributed to the use of simulated reasoning traces, which introduce additional modeling constraints and may deviate from the primary augmentation objective. In contrast, Stage 3 (w\_DPO) not only recovers but further improves performance by incorporating downstream task feedback. The improvement over Stage 1 base indicates that the AI labeler is able to identify more effective augmentation patterns, enabling the model to refine both its generation and reasoning toward better alignment with the downstream task.

\subsubsection{Impact of Different Numbers of Augmentations} 

We further analyze the effect of varying the number of augmented items. As shown in Figure~\ref{fig:augnum_ablation}, the best performance is achieved when the number of augmented items is set to 4, 6, and 10 for Beauty, Toys, and Yelp, respectively. We observe that performance initially improves as more augmented items are introduced, suggesting that additional context helps enrich short sequences. However, beyond a certain point, the performance plateaus or slightly decreases, indicating diminishing returns as additional augmentations become less informative or redundant. This suggests the existence of an optimal augmentation level that balances the benefit of added context with the risk of introducing less useful signals.

\subsubsection{Selection of Decoding Strategies}
Sampling is used to generate candidate augmentations, encouraging diversity for preference construction. However, after DPO training, we observe that greedy decoding yields better performance. This is because DPO assigns higher probability to preferred augmentations, making high-quality outputs more likely under deterministic decoding.
\section{Conclusion}\label{sec:conclusion}
In real-world applications, a large proportion of user behavior data consists of short sequences, posing significant challenges for sequential recommendation models. To address this limitation, we propose SARAF (Sequence Augmentation with Reasoning and AI Feedback), a model-agnostic framework that enhances short sequences through task-aware reverse augmentation.
SARAF integrates reasoning-aware instruction tuning and downstream feedback via an AI labeler, enabling the augmentation model to generate more coherent, interpretable, and task-relevant sequences. By aligning augmentation with downstream recommendation performance through preference optimization, SARAF effectively improves next-item prediction under sparse settings. Extensive experiments on multiple real-world datasets demonstrate the effectiveness and generality of the proposed approach.
For future work, we plan to explore adaptive augmentation strategies, such as dynamically determining the number of augmented items based on sequence characteristics. In addition, we aim to further enhance the AI labeler by incorporating LLM-based evaluation to provide more fine-grained feedback on different aspects of augmentation quality.



\bibliographystyle{ACM-Reference-Format}
\bibliography{reference}

\clearpage
\appendix
\renewcommand{\thefigure}{\thesection.\arabic{figure}}
\setcounter{figure}{0}
\section{Appendix}
\subsection{Prompt for Reasoning Construction}

\begin{figure}[hb]
	\centering
	\vspace{+0.3cm}
	\includegraphics[width=1\linewidth]{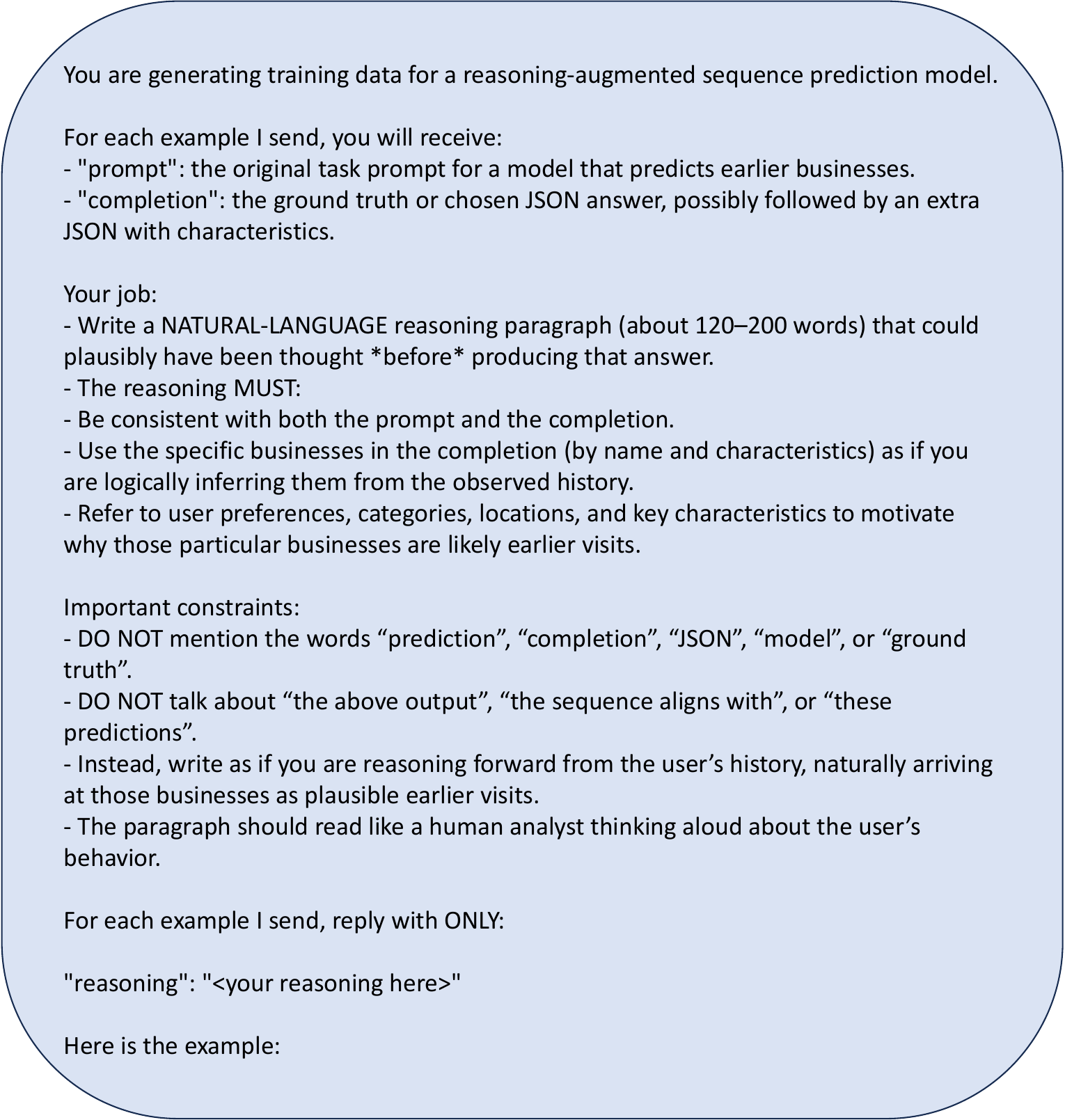}
    \caption{Prompt template for reasoning trace generation.}
	\vspace{-0.2cm}
	\label{reasoning_preparation_prompt}
\end{figure}

Figure \ref{reasoning_preparation_prompt} prompt template is used to construct reasoning traces for training. Given the original augmentation prompt and its corresponding target output, the LLM is instructed to generate a natural language reasoning paragraph that explains how the preceding interactions can be inferred from the observed sequence and contextual information. The prompt enforces consistency with both the input sequence and the target augmentation, while encouraging the reasoning to reflect key factors such as user preferences, behavioral patterns, and item characteristics. This process produces structured reasoning traces that serve as supervision signals in Stage 2.

\subsection{Prompt for Reasoning-aware Instruction Tuning}

\begin{figure}[hb]
	\centering
	\vspace{+0.3cm}
	\includegraphics[width=1\linewidth]{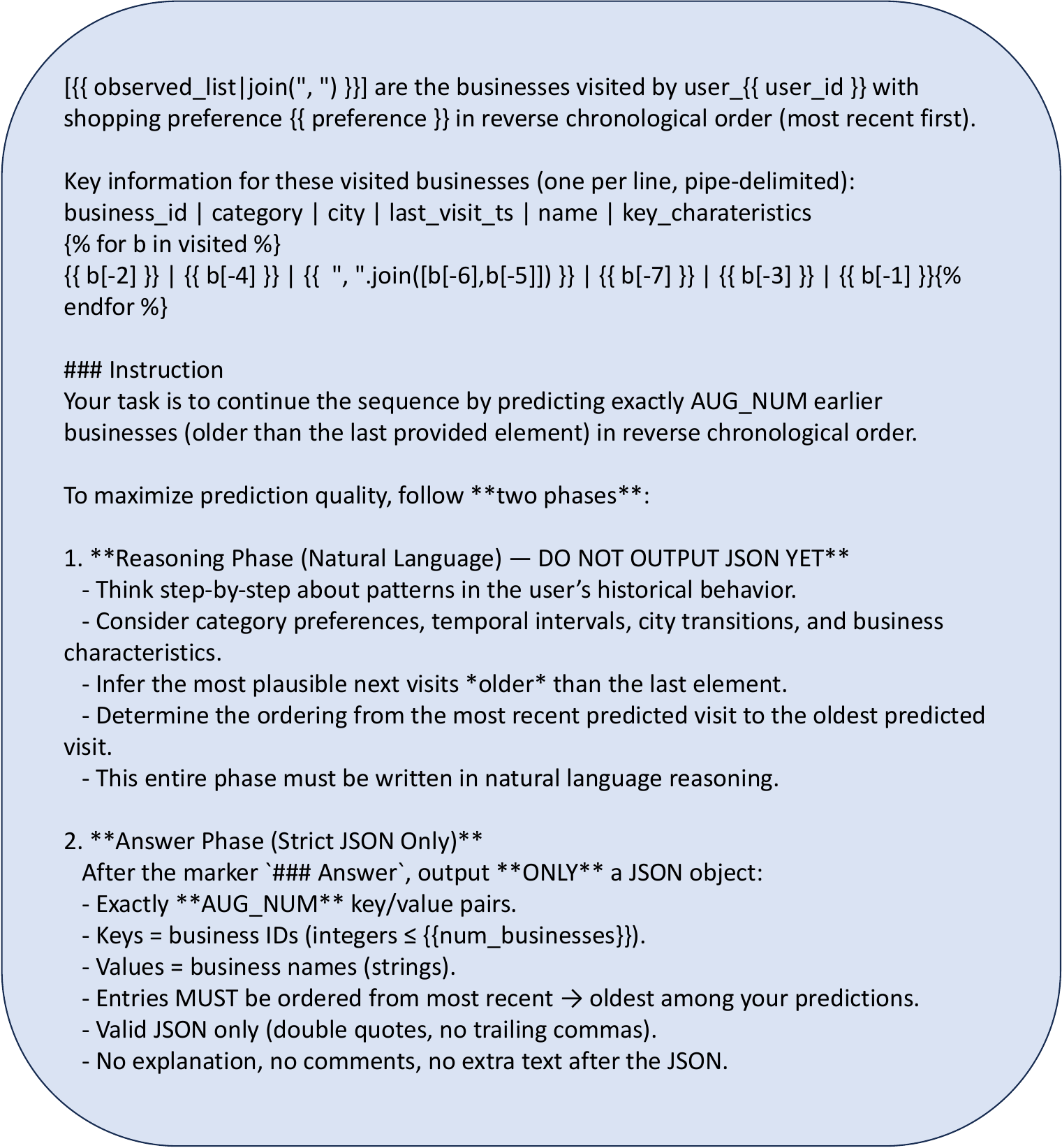}
    \caption{Prompt template for reasoning-aware instruction tuning.}
	\vspace{-0.2cm}
	\label{prompt_wreasoning}
\end{figure}

Figure \ref{prompt_wreasoning}  prompt template is used for reasoning-aware instruction tuning. It follows a two-phase structure consisting of a reasoning phase and an answer phase. In the reasoning phase, the model is guided to analyze the observed sequence and contextual signals (e.g., aspect features) and produce step-by-step natural language reasoning. In the answer phase, the model generates the augmented sequence in a structured JSON format. This design explicitly separates reasoning from generation, encouraging the model to first form a coherent rationale before producing the final output, thereby improving both the interpretability and consistency of the generated augmentations.

\end{document}